\documentclass[12pt,a4paper]{article}

\usepackage[margin=2.5cm]{geometry}
\usepackage{amsmath,amssymb}
\usepackage{authblk}
\makeatletter
\renewcommand{\AB@authnote}[1]{%
    \raisebox{0.55ex}{\normalfont\scriptsize #1}}
\renewcommand{\AB@affilnote}[1]{%
    \raisebox{0.55ex}{\normalfont\scriptsize #1}}
\makeatother
\usepackage[super,comma,sort&compress]{natbib}
\usepackage{caption}

\usepackage{graphicx}
\usepackage{bm}
\usepackage{microtype}
\usepackage{xcolor}
\usepackage[
    colorlinks=true,
    linkcolor=blue,
    citecolor=blue,
    urlcolor=blue
]{hyperref}

\usepackage{doi}

\newcommand{\ket}[1]{\lvert #1\rangle}
\newcommand{\bra}[1]{\langle #1\rvert}

\newcommand{\ii}{\mathrm{i}}

\newcommand{\fq}{\mathcal F_Q}

\newcommand{\Fb}{\overline{\mathcal F}_{B_1}}

\begin{document}
\title{AC frequency sensing with Floquet zero and $\pi$ modes}
\renewcommand{\Affilfont}{\normalfont\footnotesize}

\author[1,2,*]{Hai-Tao Ding}
\author[1,2,3,4,$\dagger$]{Leong-Chuan Kwek}

\affil[1]{Centre for Quantum Technologies,
National University of Singapore,
3 Science Drive 2, Singapore 117543}

\affil[2]{MajuLab, CNRS-UNS-NUS-NTU International
Joint Research Unit, Singapore UMI 3654, Singapore}

\affil[3]{National Institute of Education,
Nanyang Technological University,
Singapore 637616, Singapore}

\affil[4]{Quantum Science and Engineering Centre (QSec),
Nanyang Technological University, Singapore}

\affil[*]{htding.9@nus.edu.sg}
\affil[$\dagger$]{kwekleongchuan@nus.edu.sg}

\date{}
\maketitle
\begin{abstract}
In a periodically driven quantum system, the positive- and negative-frequency components of an ac field can drive the same transition and interfere. We propose a protocol that
exploits this interference to measure the field frequency using Floquet zero and $\pi$ modes, taking a driven Su--Schrieffer--Heeger chain as example. At an intracell swap, phase rotation symmetry preserves a single resonance despite cell-to-cell variations in the static potential. Weak intracell potential differences can split this resonance into a symmetric doublet centered at the signal frequency. For weak excitation and a known initial phase, end-site occupation measurements yield four times as much scan-averaged Fisher information for the unsplit resonance as for a fully resolved doublet. The integrated quantum Fisher information remains unchanged, with 75\% of it encoded in the relative phase between the modes when the doublet is fully resolved. Full-lattice simulations confirm these predictions. This fourfold enhancement can extend to other isolated Floquet pairs separated by $\pi/T$ in quasienergy.
\end{abstract}

\section{Introduction}\label{sec:intro}

The frequency of an ac field can be measured by varying the
interval between control pulses that reverse the sign of
the probe--field coupling\cite{Degen2017}.
In multipulse magnetometry and quantum lock-in detection,
the probe accumulates phase coherently when these reversals
coincide with the sign changes of the
field~\cite{deLange2011,Kotler2011}.
The timing and shape of the pulses determine the resonance
profile~\cite{Lang2015,Zopes2017}.
Correlation spectroscopy and measurements referenced to an
external clock can further exploit phase coherence across
successive interrogations
\cite{Laraoui2013,Schmitt2017,Boss2017,Glenn2018}.
For frequency estimation based on repeated population
measurements, the attainable precision depends on how
sensitive the measured probability is to the signal
frequency\cite{Macieszczak2014Bayesian,Rotem2019,Gefen2019},
and this sensitivity can vary across the scan.

In lattice systems, where site occupations provide a
natural readout for parameter estimation\cite{Gianani2023Walk},
periodic driving can reproduce the sign reversals induced
by control pulses.
For a driving period $T$, Floquet quasienergies are defined
modulo the driving frequency
$\Omega=2\pi/T$\cite{Eckardt2017Colloquium,Rudner2020Band}.
In one-dimensional Floquet topological insulators with
chiral symmetry, a zero mode and a $\pi$ mode can coexist
at the same boundary~\cite{Kitagawa2010Walk,AsbothObuse2013,Asboth2014}.
Both types of edge modes have been observed
experimentally~\cite{Kitagawa2012,Cheng2019,Ji2023}.
Since their quasienergies differ by $\Omega/2$, the two
modes acquire a relative phase of $\pi$ during each
driving period.
This phase shift gives rise to a period-doubled response
in a coherent superposition of the two
modes~\cite{Pan2020,Ji2023}.
It also reverses the sign of the transition matrix element
of a local probe between the two modes.
When $T$ equals half the period of the ac field, the field
and the transition matrix element change sign together,
allowing the transition amplitudes from successive periods
to add coherently~\cite{Iemini2024,Tsypilnikov2026}.

Previous studies have explored how to enhance quantum
sensing through spin amplification and frequency conversion
under periodic driving\cite{Jiang2022,Wang2022Mixer},
as well as by exploiting criticality in equilibrium and
Floquet systems\cite{Salvia2023Critical,Mishra2022,Yang2026}.
Related sensing schemes exploit discrete time
crystals\cite{Moon2026}, boundary time
crystals\cite{OConnor2026TimeCrystals}, and topological
states\cite{Xu2025Clock,Zhang2025Bound,Zhou2025}.
For Floquet zero and $\pi$ edge modes, the positive- and
negative-frequency components of an ac field can drive
the same transition and interfere.
Weak static disorder that breaks the quasienergy pairing
can split the resonance into a symmetric doublet centered
at the signal frequency.
Naively, one might expect that splitting a resonance
simply distributes the available frequency information
across two resolved peaks without degrading the overall
precision.
Does this intuition hold for a local occupation measurement,
or does some of the frequency information become hidden
in the relative phase of the two edge modes?

To address this question, we consider a periodically driven
Su--Schrieffer--Heeger (SSH) chain as a concrete
example~\cite{Su1979,PhysRevLett.110.200403,PhysRevA.92.023624}.
We show that, at an intracell swap, phase rotation
symmetry protects the edge-mode quasienergy spacing
against arbitrary static potentials common to the
two sites of each unit cell. Intracell potential
differences, however, break this symmetry, allowing
the quasienergy spacing to deviate from $\pi/T$.
We derive the resulting resonance splitting and
examine its effect on the interference between
the two transition amplitudes.
For weak excitation and a known initial phase, coincident
resonances yield four times the scan-averaged end-site
Fisher information of a fully resolved doublet.
The integrated two-mode quantum Fisher information remains
unchanged in this limit.
For well-separated resonances, three quarters of this
information are encoded in the relative phase of the edge
modes and are inaccessible to population measurements.
We test our analytical predictions through numerical
simulations.


\section{Boundary spectroscopy of a driven chain}\label{sec:setup}

\subsection{Drive, preparation, and measurement}

\begin{figure}[htbp]
\centering
\includegraphics[width=0.7\linewidth]{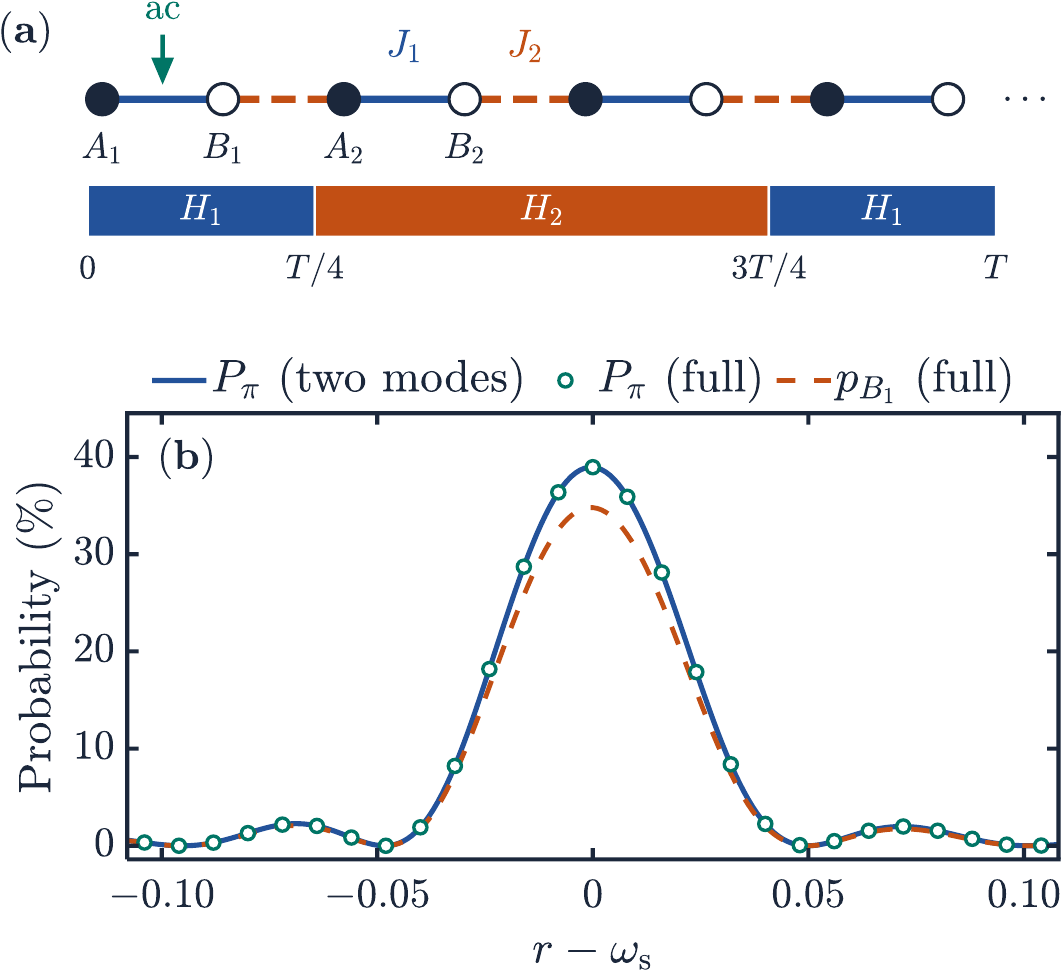}
\caption{Boundary spectroscopy of a clean
Floquet SSH chain.
(a) The drive alternates between intracell
hopping $J_1$ (solid bonds) and intercell
hopping $J_2$ (dashed bonds). The ac signal
modulates the $A_1$--$B_1$ bond throughout
the driving period $T$. The lower strip
shows the pulse sequence.
(b) Transition probability $P_\pi$ from the
zero mode to the $\pi$ mode at the left edge
as a function of the detuning
$r-\omega_s$, with $r=\pi/T$.
The solid line shows the two-mode prediction,
and the circles show the full-chain numerical
results. The dashed line gives the occupation
probability $p_{B_1}$ obtained from the same
full-chain evolution.
Here $N=24$, $a=\pi/2$, $d=0.8\pi$,
$M=64$, $b=0.020$, $\omega_s=\pi$,
and $\varphi=0$.}
\label{fig:setup}
\end{figure}

Consider an open chain of $N$ unit cells with sites $A_j,B_j$. Define $X_j=\ket{A_j}\bra{B_j}+\mathrm{H.c.}$ and $Y_j=\ket{B_j}\bra{A_{j+1}}+\mathrm{H.c.}$ Consider two Hamiltonians
\begin{equation}
\begin{aligned}
 H_1&=J_1\sum_{j=1}^{N}X_j+V_D,\\
 H_2&=J_2\sum_{j=1}^{N-1}Y_j+V_D, \\
 V_D&=\sum_{j=1}^N\sum_{\alpha=A,B}
 V_{\alpha,j}\ket{\alpha_j}\bra{\alpha_j},
 \label{eq:drive}
\end{aligned}
\end{equation}
with $V_D$ the onsite disorder.
We use the symmetric
time frame [Fig.~\ref{fig:setup}(a)], with the corresponding Floquet operator $U$ in the absence of a signal
\begin{equation}
 U=e^{-iH_1T/4}e^{-iH_2T/2}e^{-iH_1T/4},
 \label{eq:u}
\end{equation}
with evolution period $T$.
The unknown angular frequency $\omega_s$ enters
through a modulation of the first bond $X_1$,
\begin{equation}
H_{\rm s}(t)=b\cos(\omega_st+\varphi)X_1,
\end{equation}
where $b$ and $\varphi$ denote the amplitude and
initial phase of the modulation, respectively.
The modulation acts throughout the driving period.

We scan $r=\pi/T$ at fixed pulse angles $a=J_1T/2$ and $d=J_2T/2$. Both hopping amplitudes must therefore be adjusted as $T$ changes. The site potentials and the signal amplitude remain fixed during a scan. Throughout the main text, we assume a known initial
phase $\varphi=0$.
The effect of an unknown initial phase is discussed in Appendix~\ref{app:info}. 

In the clean chain, the Floquet operator satisfies
the chiral symmetry relation $\Gamma U\Gamma=U^\dagger$,
where $\Gamma=I_N\otimes\sigma_z$ and $\sigma_z$
acts in the sublattice basis $(A,B)$.
The left zero and $\pi$ modes have support on
opposite sublattices. For $a=\pi/2$, the transfer matrices in Ref.~\cite{gannot2015effectsdisorder1dfloquet} yield the
 normalized left-edge profiles
\begin{align}
 \ket{0_c}&=\mathcal N\sum_{j=1}^N(-\rho)^{j-1}\ket{A_j},\nonumber\\
 \ket{\pi_c}&=\mathcal N\sum_{j=1}^N\rho^{j-1}\ket{B_j},
 \label{eq:modes}
\end{align}
where $\mathcal{N}^2=(1-\rho^2)/(1-\rho^{2N})$
and $\rho=\cot(d/2)$. We assume $|\rho|<1$ and neglect the exponentially small
hybridization between the two ends. 

As shown in Eq.~\eqref{eq:modes}, the clean $\pi$ mode has its
largest weight at site $B_1$, where the zero mode
has no support. Weak onsite disorder only slightly
modifies these edge-state profiles as long as the
two modes remain spectrally isolated from the bulk.
The occupation of $B_1$ therefore provides a natural
probe of the resonant transition between the two
edge modes.
In both clean and disordered chains, we prepare the
system in $|0_c\rangle$. This choice allows us to
use the same initial state throughout the scan
without prior knowledge of the disorder realization.
After $M$ driving periods in the presence of the ac
signal, we measure the occupation probability
$p_{B_1}=|\langle B_1|\psi(MT)\rangle|^2$.
For comparison, we also calculate the transition
probability $P_\pi$ between the two left-edge
Floquet eigenstates of the chain. In a disordered
chain, these eigenstates depend on the specific
disorder realization. Measuring $P_\pi$ would
therefore require preparing one of these eigenstates
and projecting the final state onto the other for
each disorder realization.

\subsection{Micromotion and the clean resonance}

The zero and $\pi$ modes acquire a relative phase
of $\pi$ after each driving period. However, their
coupling to the continuous ac signal also depends
on the micromotion within each period. This distinction is important in Floquet spectroscopy~\cite{Goldman2014,Eckardt2015,Silveri2013,Engelhardt2021,Wang2021Rules}. Let $U_c(t)$ denote the time-evolution operator
of the clean chain in the absence of the signal.
At $t=(m+x)T$ with $0\leq x<1$, the matrix
element of $X_1$ between the two time-evolved
edge states is
\begin{equation}
\langle\pi_c|U_c^\dagger(t)X_1U_c(t)|0_c\rangle
=(-1)^m\mathcal{N}^2f(x),
\end{equation}
where $f(x)$ is given by
\begin{equation}
f(x)=
\begin{cases}
1, & 0\leq x<1/4, \\[4pt]
\dfrac{\sin[d(1-2x)]}{\sin(d/2)},
& 1/4\leq x<3/4, \\[6pt]
-1, & 3/4\leq x<1.
\end{cases}
\label{eq:clean-f}
\end{equation}
We neglect the coupling between the two left-edge
modes and all other Floquet modes. Within this
two-mode approximation, the transition
probability from $|0_c\rangle$ to $|\pi_c\rangle$
after $M$ driving periods is
\begin{equation}
\begin{aligned}
P_\pi &= \sin^2\Theta,\\
\Theta &= bT\mathcal{N}^2D(q,d)
\frac{\sin(M\delta)}{2\sin(\delta/2)},
\end{aligned}
\label{eq:transition}
\end{equation}
where $q=\omega_sT$ and $\delta=q-\pi$.
The explicit expression for $D(q,d)$ and the derivation
of the transition probability for an arbitrary initial
phase $\varphi$ are given in Appendix~\ref{app:modes}. The occupation probability
at site $B_1$ is related to the transition
probability by $p_{B_1}=\mathcal{N}^2P_\pi$.
As shown in Fig.~\ref{fig:setup}(b), the analytical prediction
of Eq.~\eqref{eq:transition} agrees well with
the numerical results obtained from the full
time evolution. When $r=\omega_s$, the ac signal resonantly
couples the zero and $\pi$ modes, leading to a
pronounced resonance peak in the occupation
probability $p_{B_1}$ and $P_{\pi}$. The unknown signal frequency
$\omega_s$ can therefore be determined by
scanning $r=\pi/T$ and measuring the occupation
probability at site $B_1$.

\section{Quasienergy pairing and resonance splitting}
\label{sec:pair}

\subsection{Symmetry-protected quasienergy spacing}
\label{equal_potential}


In the clean chain, chiral symmetry protects
the zero and $\pi$ edge modes against
symmetry-preserving variations in the hopping
amplitudes~\cite{Asboth2014,Balabanov2017}. Static onsite disorder
generally breaks this symmetry and shifts both
quasienergies. We show that, under certain
conditions, a different symmetry preserves
their quasienergy spacing at $\pi/T$ for
every disorder realization.

Let $U|\alpha\rangle=\lambda_\alpha|\alpha\rangle$,
with $\lambda_\alpha=e^{-i\theta_\alpha}$ and
$\alpha\in\{0,\pi\}$. The labels $0$ and $\pi$ refer
to the states continuously connected to the clean
left-edge modes. We define the deviation of the eigenphase
difference from $\pi$ as
\begin{equation}
 \eta=\arg(-\lambda_0/\lambda_\pi),\qquad
 \Delta=\frac{\eta}{T}.
 \label{eq:Delta}
\end{equation}
The quasienergy spacing between the two edge
modes is then $\Delta E=r+\Delta$, defined
modulo $2r=2\pi/T$. We consider site potentials
satisfying $V_{A,j}=V_{B,j}=v_j$, where $v_j$
can vary arbitrarily from cell to cell.
To make the symmetry explicit, we shift the time
origin in Eq.~\eqref{eq:u} back by $T/4$, yielding
$U'=e^{-iH_2T/2}e^{-iH_1T/2}$.
At $a=\pi/2$, the intracell step swaps the two sites of each unit cell up to a cell-dependent phase,
\begin{equation}
e^{-iH_1T/2}
=\bigoplus_{j=1}^{N}
(-i)e^{-iv_jT/2}\sigma_x.
\end{equation}
Introduce the local sign operator
\begin{equation}
 S=\sum_{j=1}^N(-1)^{j-1}
 \left(\ket{A_j}\bra{A_j}-\ket{B_j}\bra{B_j}\right).
\end{equation}
It follows that
\begin{equation}
 SU'S=-U'.
 \label{eq:pair}
\end{equation}
The phase rotation symmetry~\cite{Delplace2017} in
Eq.~\eqref{eq:pair} ensures that the quasienergy spacing
between the two spectrally isolated left-edge modes remains fixed
at $\Delta E=\pi/T$ for every disorder realization
satisfying $V_{A,j}=V_{B,j}$.

\subsection{Disorder-induced shift of the quasienergy spacing}
\label{three_dis}
We now consider the more general case in which
the onsite potentials within each unit cell can
differ. We assume that the disorder is sufficiently
weak for both edge modes to remain localized at
the left boundary and spectrally isolated from
the bulk states. At $a=\pi/2$, first-order
Floquet perturbation theory~\cite{Balabanov2017,rodriguez2018floquet}
gives
\begin{equation}
\Delta^{(1)}
=\frac{1}{\pi}\sum_{j=1}^{N}
w_j(V_{B,j}-V_{A,j}),
\qquad
w_j=\mathcal{N}^2\rho^{2(j-1)}.
\label{eq:delta_first}
\end{equation}
The derivation is given in Appendix~\ref{app:pert}.
This shows that only
the potential difference within each unit cell
contributes to the deviation of the quasienergy
spacing at first order, with the largest
contribution coming from the boundary cell.

In the following, we consider three types of onsite disorder:
equal potentials ($V_{B,j}=V_{A,j}$), independent potentials,
and opposite potentials ($V_{B,j}=-V_{A,j}$).
In all three cases, the onsite potentials are uniformly
distributed over $[-V,V]$ and are statistically independent
between different unit cells.

\subsection{Resonance splitting}
\label{sec:edge-splitting}
\begin{figure}[htbp]
\centering
\includegraphics[width=\linewidth]{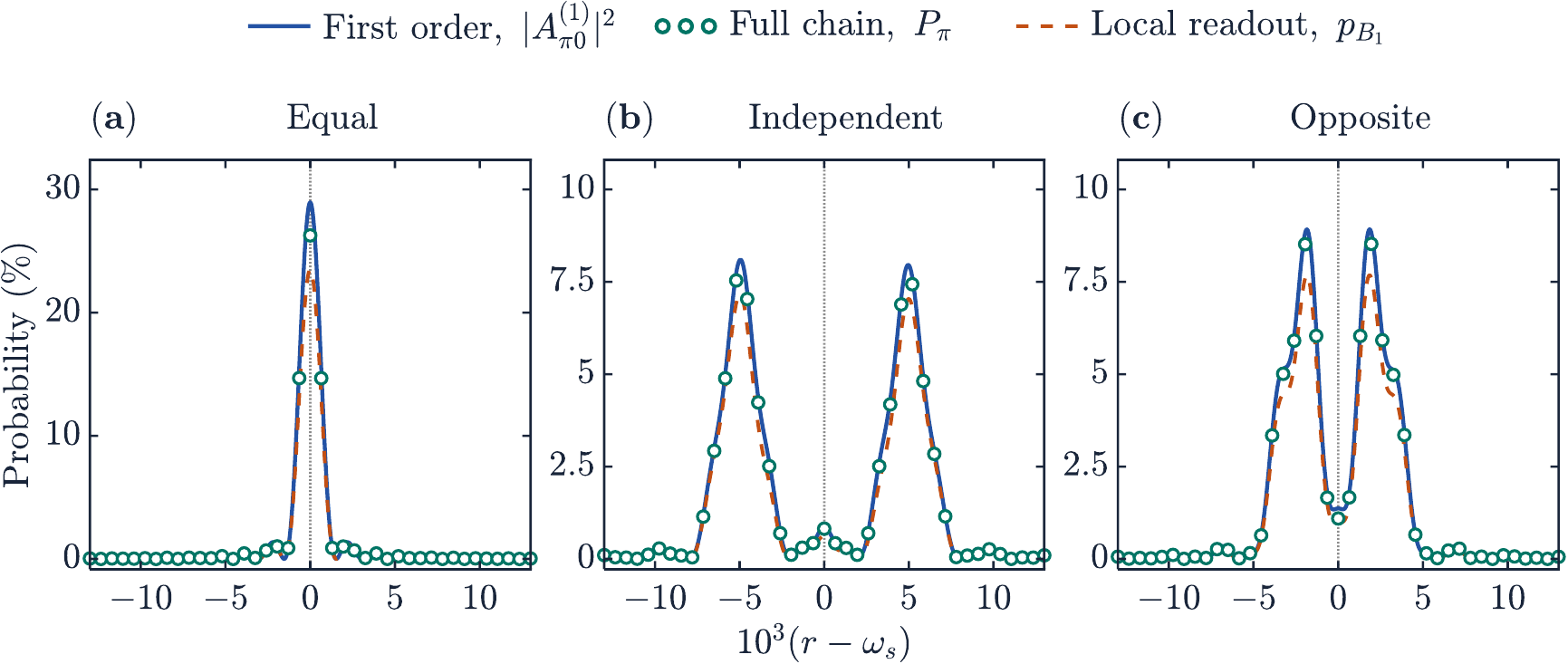}
\caption{
Resonance profiles for (a) equal, (b) independent,
and (c) opposite onsite potentials within each unit cell.
Each panel shows the results for a single disorder realization.
The blue solid lines show $|A_{\pi0}^{(1)}|^2$
obtained from Eq.~\eqref{eq:iv-amplitude}.
The green circles show the transition probability $P_\pi$
between the two edge modes of the disordered chain
obtained from the full lattice dynamics.
The orange dashed lines show the end-site occupation
$p_{B_1}$ for the clean initial state $|0_c\rangle$.
The vertical dotted lines mark $r=\omega_s$.
The parameters are $N=24$, $a=\pi/2$, $d=0.8\pi$,
$V=0.03$, $M=2048$, $b=5\times10^{-4}$,
$\omega_s=\pi+0.006$, and $\varphi=0$.
}
    \label{fig:doublet}
\end{figure}
Since quasienergies are defined modulo $2\pi/T$, the positive- and
negative-frequency components of the ac signal can drive the
same edge-mode transition. Near $r=\omega_s$, the resonance
conditions are
$\Delta E=r+\Delta=\omega_s$ and $\Delta E=r+\Delta=2r-\omega_s$.
At fixed pulse angles, $\Delta^{(1)}$ is independent of $r$,
so the two resonances lie at $r=\omega_s\pm\Delta^{(1)}$
to first order in the onsite potentials. At finite times,
interference between the two amplitudes can shift the peaks
away from these positions.

Let $t=MT$ be the interrogation time and define
\begin{equation}
u=t(\omega_s-r),\qquad v=t\Delta.
\label{eq:iv-uv}
\end{equation}
For weak disorder and weak excitation, the transition probability
near resonance takes the form (Appendix~\ref{app:resolution})
\begin{equation}
P_\pi\simeq b^2t^2\mathcal{N}^4 D^2(\pi,d)L(u,v),
\label{eq:iv-prob}
\end{equation}
where $L(u,v)=|C(u,v)|^2$. For $\varphi=0$,
\begin{equation}
C(u,v)=\int_0^1 e^{ivs}\cos(us)\,ds.
\label{eq:iv-C}
\end{equation}
When $\Delta=0$, the two resonances coincide and
$L(u,0)=\operatorname{sinc}^2 u$. A nonzero $\Delta$ reduces
the central response to $L(0,v)=\operatorname{sinc}^2(v/2)$.
As $t|\Delta|$ increases, two peaks can emerge. Over a narrow
scan, we can neglect the variation of $t$ and $\Delta$ with $r$.
The symmetry $L(-u,v)=L(u,v)$ then fixes the midpoint of the
two peaks at $r=\omega_s$.

Figure~\ref{fig:doublet} compares first-order perturbation
theory in $b$ with the full lattice dynamics. Equal intracell
potentials preserve the spacing $\pi/T$ and yield a single
peak at $r=\omega_s$ [panel (a)]. For the independent and
opposite potentials in panels (b) and (c), the resonance splits even in a single disorder realization.
The theory reproduces the peak positions but slightly overestimates
the peak heights, most visibly in panel (a). The same splitting
appears in $p_{B_1}$ for the clean initial state $|0_c\rangle$.

\section{Frequency information in the boundary occupation}\label{sec:info}

\subsection{Information per interrogation}

Although the resonance doublet remains centered at
the signal frequency $\omega_s$, it is unclear how
the splitting affects the precision of frequency
estimation from the  occupation probability $p_{B_1}$. To address this question, we compare the classical
Fisher information obtained from this measurement
with the quantum Fisher information of the final state. At a fixed scan frequency $r$, let
$\partial=\partial_{\omega_s}$ and $p=p_{B_1}$.
The classical Fisher information for the binary
measurement is~\cite{Degen2017}
\begin{equation}
\mathcal F_{B_1}=\frac{(\partial p)^2}{p(1-p)}.
\label{classF}
\end{equation}
The pure-state quantum Fisher information (QFI) is~\cite{Braunstein1994,Barndorff2000,Paris2009}
\begin{equation}
\fq=4\left(\langle\partial\psi|\partial\psi\rangle-
|\langle\psi|\partial\psi\rangle|^2\right).
 \label{eq:QFI}
\end{equation}
For a pure state, the QFI is related to the quantum
metric by $\mathcal F_Q=4g_{\omega_s\omega_s}$,
which quantifies the distinguishability of neighboring
quantum states under infinitesimal changes in the
signal frequency\cite{provost1980riemannian,kolodrubetz2017geometry}.
For $0<p<1$, the classical Fisher information
is bounded by the QFI,
$\mathcal F_{B_1}\leq\mathcal F_Q$~\cite{Braunstein1994,Barndorff2000}.

For a fixed disorder realization, we define the Fisher
information averaged over $K$ scanning frequencies as
\begin{equation}
\overline{\mathcal F}
=\frac{1}{K}\sum_{k=1}^{K}\mathcal F(r_k).
\label{eq:scan-average}
\end{equation}
At each scanning frequency $r_k$, we perform
$n$ independent measurements, giving a total
of $Kn$ measurements. The total Fisher
information is therefore
$Kn\overline{\mathcal F}$.

We assume
that the signal frequency $\omega_s$ is the
only unknown parameter. The variance of any locally unbiased estimator
$\hat{\omega}_s$ is bounded by the
Cram\'er--Rao inequality
\cite{Pezze2018Quantum,Toth2014Metrology},
\begin{equation}
    \operatorname{Var}(\hat{\omega}_s)
    \geq \frac{1}{Kn\overline{\mathcal F}}.
    \label{eq:CRB}
\end{equation}
For a fixed number of measurements, greater Fisher
information allows for more precise frequency estimation.

\subsection{Effect of resonance splitting on Fisher information}

For weak excitation ($P_\pi\ll 1$), we assume that
the resonant contribution dominates the end-site
occupation and obtain
\begin{equation}
    p\simeq\mathcal N^2P_\pi
    \simeq\mathcal N^6D^2(\pi,d) b^2t^2L(u,v),
    \label{eq:pkappa}
\end{equation}
Using $p\ll 1$ and $\partial_{\omega_s}u=t$
in Eq.~\eqref{classF}, we find
\begin{equation}
    \mathcal F_{B_1}
    \simeq\mathcal N^6D^2(\pi,d) b^2t^4
    \frac{[\partial_u L(u,v)]^2}{L(u,v)}.
    \label{eq:FI_local}
\end{equation}
Then consider a dense scan of $r=\pi/T$ over the interval
$[r_{\min},r_{\max}]$ with width
$W=r_{\max}-r_{\min}\ll\omega_s$.
We assume that both resonance peaks lie well
within the scan interval. Since $r\simeq\omega_s$ near resonance,
we approximate $t=M\pi/r$ by $M\pi/\omega_s$
in the prefactor of Eq.~\eqref{eq:FI_local}.
Using $u=t(\omega_s-r)$, we obtain
$du/dr=-t\omega_s/r\simeq-t$. Extending the integration limits in $u$ to
$-\infty$ and $+\infty$, we obtain
\begin{equation}
\begin{aligned}
 \Fb&\simeq\frac{\mathcal N^6D^2(\pi,d)b^2t^3}{W}J(v),\\
 J(v)&=\int_{-\infty}^{\infty}
 \frac{[\partial_u L(u,v)]^2}{L(u,v)}\,du .
 \label{eq:J}
\end{aligned}
\end{equation}
For $v=0$, $L(u,0)=\operatorname{sinc}^2u$.
Using $\int_{-\infty}^{\infty}
[\operatorname{sinc}'(u)]^2du=\pi/3$,
we get $J(0)=4\pi/3$.
For $|v|\gg1$, each resonance peak has the
approximate form
$\frac{1}{4}\operatorname{sinc}^2[(u\mp v)/2]$
and contributes $\pi/6$ to $J(v)$, giving
$J(v)\rightarrow\pi/3$.
Thus, for the same coupling strength,
interrogation time, and scan width,
\begin{equation}
    \frac{\overline{\mathcal F}_{B_1}(0)}
    {\overline{\mathcal F}_{B_1}(v)}
    =\frac{J(0)}{J(v)}
    \xrightarrow{|v|\to\infty}4.
    \label{eq:ratio}
\end{equation}
For the same total number of measurements,
this fourfold enhancement of the Fisher
information reduces the Cram\'er--Rao lower
bound on the standard deviation of
$\hat{\omega}_s$ by a factor of two.



To understand why resonance splitting reduces the
Fisher information accessible through a population
measurement, we write
$C(u,v)=R(u,v)e^{i\chi(u,v)}$.
While the transition probability depends only
on $R$, the QFI also contains a contribution
from the relative phase $\chi$~\cite{Facchi2010}.
To leading order in $bt$, these two contributions
are determined by
\begin{equation}
|\partial_u C|^2
=(\partial_u R)^2+R^2(\partial_u\chi)^2.
\label{eq:phase}
\end{equation}
Using Parseval's identity, we obtain
\begin{equation}
4\int_{-\infty}^{\infty}
|\partial_u C|^2\,du
=4\pi\int_0^1s^2|e^{ivs}|^2\,ds
=\frac{4\pi}{3},
\label{eq:parseval}
\end{equation}
independent of $v$ (see Appendix~\ref{app:info}).
Thus, to leading order, the integrated
two-mode QFI remains unchanged as the two
resonances separate. For well-separated
resonances, three quarters of the integrated
QFI are carried by the relative phase and
are inaccessible to population measurements
in the edge-mode basis. 

This fourfold enhancement is {\bf not specific} to the SSH model.
Under the same excitation and scan conditions, it extends
to isolated pairs of Floquet states separated by $\pi/T$,
provided that the two frequency components of the signal
couple with equal strength and the measured probability
is proportional to the transferred population
(see Appendix~\ref{app:info}).

\begin{figure}[htbp]
\centering
\includegraphics[width=\linewidth]{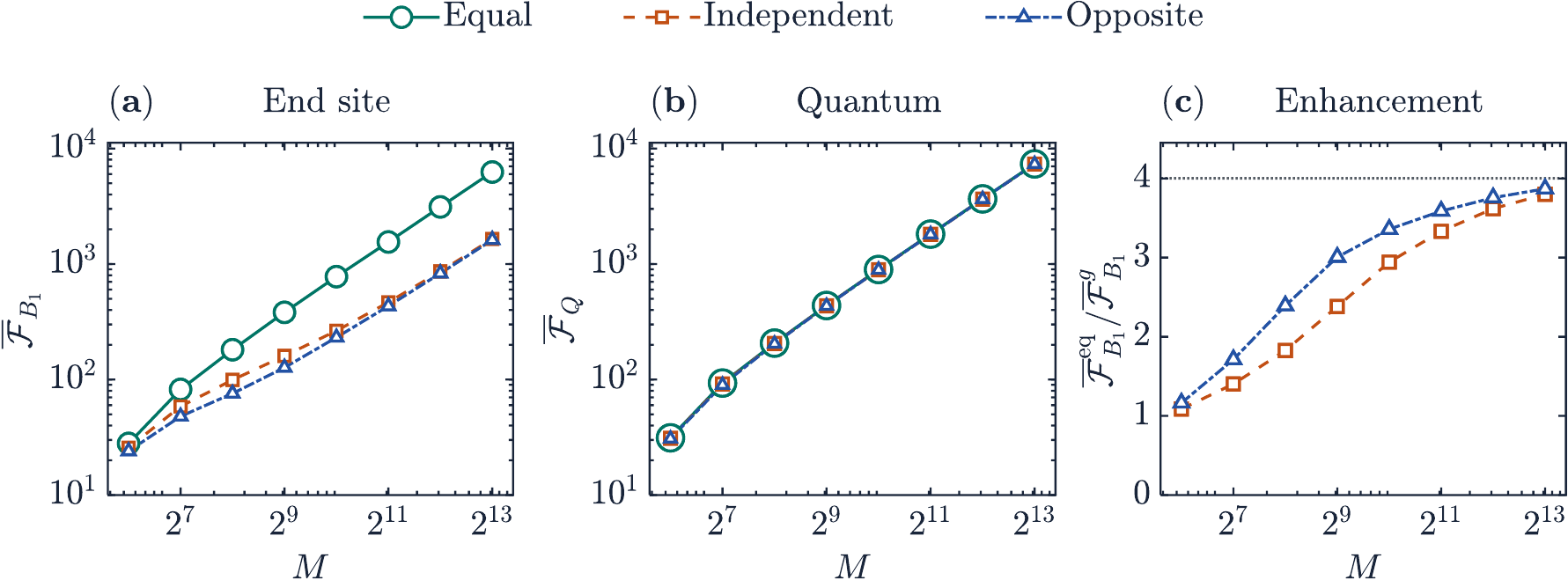}
\caption{Disorder-averaged Fisher information from the full
lattice dynamics at fixed $bM=0.25$.
(a) End-site Fisher information
$\overline{\mathcal F}_{B_1}$ and
(b) quantum Fisher information
$\overline{\mathcal F}_Q$ for equal, independent,
and opposite intracell potentials.
(c) Ratio of the end-site Fisher information for equal
potentials to that for independent (squares) or opposite
(triangles) potentials, calculated from the disorder
averages in (a).
The horizontal dotted line marks the limiting value of
four predicted by Eq.~\eqref{eq:ratio}.
For each realization, we average over $K$ equally spaced
scan frequencies in $[\pi-0.04,\pi+0.04]$, with $K=161$
for $M\leq 2048$, $K=321$ for $M=4096$, and $K=641$
for $M=8192$.
We then average over $10^4$ disorder realizations per
ensemble.
Other parameters are $N=24$, $a=\pi/2$, $d=0.8\pi$,
$V=0.03$, $\omega_s=\pi+0.006$, and $\varphi=0$.}
    \label{fig:fi}
\end{figure}
To test the analytical predictions, we simulate the
full lattice dynamics for the three disorder ensembles. For each type, we average
$\overline{\mathcal{F}}$ [Eq.~\eqref{eq:scan-average}] over $10^4$
disorder realizations.
We set $bM=0.25$ throughout Fig.~\ref{fig:fi} to keep the
excitation weak.
Increasing $M$ narrows the resonance peaks while
keeping $bt$ unchanged at each scan frequency.
The three ensembles yield similar end-site Fisher
information at $M=64$, but the information grows more
rapidly for equal intracell potentials
[Fig.~\ref{fig:fi}(a)].
In contrast, the QFI is nearly independent of
the type of onsite disorder [Fig.~\ref{fig:fi}(b)].

Both enhancement factors in Fig.~\ref{fig:fi}(c)
approach the limiting value of four predicted by
Eq.~\eqref{eq:ratio}.
At $M=8192$, the enhancement is approximately $3.80$
relative to independent potentials and $3.87$ relative
to opposite potentials.
At finite $M$, the two resonances remain unresolved
in realizations with small $|\Delta|$.
These realizations retain more frequency information
in the end-site occupation and thus reduce the
enhancement after disorder averaging.
Opposite potentials typically produce larger splittings
than independent potentials, so the corresponding
ratio approaches four more rapidly.

\section{Discussion and conclusions}\label{sec:discussion}

We have proposed a protocol for measuring the frequency of
an ac field using Floquet zero and $\pi$ modes.
The protocol exploits the interference between the transition
amplitudes induced by the positive- and negative-frequency
components of the field.
Using a driven SSH chain as an example, we have shown how
the signal frequency can be determined by varying the driving
period and measuring the occupation of a single boundary site.
At an intracell swap, phase rotation symmetry protects the
quasienergy spacing of $\pi/T$ for equal intracell potentials,
even when chiral symmetry is broken.
Potential differences within unit cells can lift this pairing
and split the resonance into a doublet that remains centered
at the signal frequency in the weak-disorder limit.

Although the midpoint of the doublet still identifies the
signal frequency, resonance splitting reduces the precision
attainable from the end-site occupation.
For weak excitation and a known initial phase, the unsplit
resonance yields four times as much scan-averaged end-site
Fisher information as a fully resolved doublet.
The integrated quantum Fisher information remains unchanged, with three quarters of it encoded in the
relative phase between the modes when the doublet is fully
resolved.
The full-lattice simulations support this interpretation.
This fourfold enhancement extends to other isolated Floquet
pairs separated in quasienergy by $\pi/T$, provided that
the two frequency components couple with equal strength
and the measured probability is proportional to the
transferred population.

These predictions can be tested in programmable lattices
by varying the correlations between onsite potentials within
each unit cell while keeping their individual distributions
fixed.
The enhancement is substantially reduced when the initial
signal phase is unknown.
For freely running signals, measurements referenced to an
external clock or measurements of an additional quadrature
may help recover the phase
information~\cite{Schmitt2017,Boss2017,LZ2024,PhysRevB.88.220410}.

\section*{Data availability}

The data supporting the findings of this study are
available from the corresponding authors upon
reasonable request.

\section*{Code availability}

The codes used in this study are available
from the corresponding authors upon reasonable request.

\section*{Acknowledgements}
H.-T.~Ding thanks the Young Researcher Development Grant from Centre for Quantum Technologies, National University of Singapore (25-YRCDG-DHT). KLC and H.-T.~Ding are supported by Singapore Ministry of Education grant number: T2EP50223-0022. 

\section*{Author contributions}

H.-T.D. and L.-C.K. jointly conceived the idea for this work.
H.-T.D. developed the theoretical framework, performed the
analytical derivations and numerical simulations, and wrote
the initial draft of the manuscript.
L.-C.K. supervised the project.
Both authors discussed the results and contributed to the
revision of the manuscript.

\section*{Competing interests}

The authors declare no competing interests.

\appendix

\counterwithin*{equation}{section}
\renewcommand{\theequation}{\thesection\arabic{equation}}
\renewcommand{\theHequation}{app.\Alph{section}.\arabic{equation}}

\section{Micromotion and transition probability}
\label{app:modes}

For the clean chain at $a=\pi/2$, Eq.~\eqref{eq:modes}
gives $u_j=\langle A_j|0_c\rangle=\mathcal N(-\rho)^{j-1}$
and $v_j=\langle B_j|\pi_c\rangle=\mathcal N\rho^{j-1}$,
where $\rho=\cot(d/2)$. We neglect the exponentially
small hybridization between the two ends of the chain.

The columns of
$\Phi(t)=U_c(t)(|0_c\rangle,|\pi_c\rangle)$
are the two modes evolved in the absence of the signal.
The Pauli matrices below act in this ordered basis.
At $t=0$,
$\Phi^\dagger(0)X_1\Phi(0)=\mathcal N^2\sigma_x$.
This matrix remains constant during the first quarter
of the period because $[H_1,X_1]=0$.

Denote the two amplitudes at site $\ell$ by the row
vector
$\boldsymbol{\psi}_\ell(x)=\langle\ell|\Phi(xT)$.
At $x=1/4$, the intracell rotation through
$J_1T/4=\pi/4$ gives
\begin{equation}
 \begin{pmatrix}
   \boldsymbol{\psi}_{A_1}(1/4)\\
   \boldsymbol{\psi}_{B_1}(1/4)\\
   \boldsymbol{\psi}_{A_2}(1/4)
 \end{pmatrix}
 =\frac{\mathcal N}{\sqrt{2}}
 \begin{pmatrix}
   1 & -i\\
   -i & 1\\
   -\rho & -i\rho
 \end{pmatrix}.
 \label{eq:edge-quarter}
\end{equation}

During the intercell step, $A_1$ is isolated and
$B_1$ couples only to $A_2$. Since
$\boldsymbol{\psi}_{A_2}(1/4)
=-i\rho\,\boldsymbol{\psi}_{B_1}(1/4)$,
the rotation through $z=2d(x-1/4)$ yields
\begin{equation}
 \begin{aligned}
 \boldsymbol{\psi}_{B_1}(x)
 &=\cos z\,\boldsymbol{\psi}_{B_1}(1/4)
   -i\sin z\,\boldsymbol{\psi}_{A_2}(1/4)\\
 &=(\cos z-\rho\sin z)
   \boldsymbol{\psi}_{B_1}(1/4).
 \end{aligned}
 \label{eq:edge-intercell}
\end{equation}
Since $\boldsymbol{\psi}_{A_1}$ is constant, the
projected matrix
$\boldsymbol{\psi}_{A_1}^\dagger
\boldsymbol{\psi}_{B_1}+\mathrm{H.c.}$
acquires the same real factor,
\begin{equation}
 \cos z-\rho\sin z
 =\frac{\sin(d/2-z)}{\sin(d/2)}
 =\frac{\sin[d(1-2x)]}{\sin(d/2)}.
\end{equation}
At $x=3/4$ this factor is $-1$. The final intracell
step leaves the projected matrix unchanged.

After each period the zero mode returns to itself,
while the $\pi$ mode changes sign. Thus, for
$t=(m+x)T$, we have
$\Phi(t)=\Phi(xT)\sigma_z^m$ and
\begin{equation}
 \Phi^\dagger(t)X_1\Phi(t)
 =(-1)^m\mathcal N^2 f(x)\sigma_x,
 \label{eq:edge-matrix}
\end{equation}
with $f(x)$ as given in Eq.~\eqref{eq:clean-f}.

Within the two-mode approximation, we write
$|\psi(t)\rangle=\Phi(t)\boldsymbol{c}(t)$.
Since $\Phi(t)$ already accounts for the signal-free
evolution, the Schr\"odinger equation reduces to
\begin{equation}
 i\dot{\boldsymbol{c}}(t)
 =b\cos(\omega_s t+\varphi)
 \Phi^\dagger(t)X_1\Phi(t)\boldsymbol{c}(t).
 \label{eq:edge-evolution}
\end{equation}
By Eq.~\eqref{eq:edge-matrix}, the projected
Hamiltonian is proportional to $\sigma_x$ at all
times. The evolution over $M$ periods thus gives
$\boldsymbol{c}(MT)=
e^{-i\Theta(\varphi)\sigma_x}\boldsymbol{c}(0)$,
where $\Theta(\varphi)$ is the sum of the rotation
angles over the $M$ periods.

To evaluate the rotation in one period, we use
$f(1-x)=-f(x)$ and set $q=\omega_sT$.
Pairing the two halves of the period gives
\begin{equation}
 \int_0^1 f(x)e^{iqx}\,dx
 =-i e^{iq/2}D(q,d),
 \label{eq:edge-fourier}
\end{equation}
where
$D(q,d)=2\int_0^{1/2}f(1/2-y)\sin(qy)\,dy$.
Splitting this integral at $y=1/4$ gives
\begin{equation}
 \begin{aligned}
 D(q,d)
 &=2\int_{1/4}^{1/2}\sin(qy)\,dy\\
 &\quad+\frac{2}{\sin(d/2)}
 \int_0^{1/4}\sin(2dy)\sin(qy)\,dy\\
 &=\frac{2[\cos(q/4)-\cos(q/2)]}{q}\\
 &\quad+\frac{\operatorname{sinc}[(2d-q)/4]
 -\operatorname{sinc}[(2d+q)/4]}
 {4\sin(d/2)},
 \end{aligned}
 \label{eq:D}
\end{equation}
with $\operatorname{sinc}z=\sin z/z$.
For $\delta=q-\pi$, the rotation angle in period
$m$ is
\begin{equation}
 \begin{aligned}
 \Theta_m
 &=bT\mathcal N^2(-1)^m
 \int_0^1 f(x)\cos[(m+x)q+\varphi]\,dx\\
 &=bT\mathcal N^2D(q,d)
 \cos\!\left[(m+\tfrac12)\delta+\varphi\right].
 \end{aligned}
 \label{eq:edge-period}
\end{equation}
Here we used $(-1)^me^{imq}=e^{im\delta}$ and
$-ie^{iq/2}=e^{i\delta/2}$.
Summing over $M$ periods gives
\begin{equation}
 \begin{aligned}
 \Theta(\varphi)
 &=\sum_{m=0}^{M-1}\Theta_m\\
 &=bT\mathcal N^2D(q,d)
 \frac{\sin(M\delta/2)}{\sin(\delta/2)}
 \cos\!\left(\frac{M\delta}{2}+\varphi\right).
 \end{aligned}
 \label{eq:edge-angle}
\end{equation}

For the initial state $|0_c\rangle$, the amplitude
of $|\pi_c\rangle$ at $t=MT$ is
$-i(-1)^M\sin\Theta(\varphi)$.
Since $\langle B_1|0_c\rangle=0$ and
$\langle B_1|\pi_c\rangle=\mathcal N$, we obtain
\begin{equation}
 P_\pi=\sin^2\Theta(\varphi),\qquad
 p_{B_1}=\mathcal N^2 P_\pi .
 \label{eq:edge-probability}
\end{equation}
At resonance,
$\Theta(\varphi)=bMT\mathcal N^2D(\pi,d)\cos\varphi$.
For arbitrary detuning, setting $\varphi=0$ in
Eq.~\eqref{eq:edge-angle} gives
\begin{equation}
 \Theta(0)=bT\mathcal N^2D(q,d)
 \frac{\sin(M\delta)}{2\sin(\delta/2)},
\end{equation}
which recovers Eq.~\eqref{eq:transition}.

\section{Differential quasienergy shift}\label{app:pert}

Multiply the static potential in both steps by a parameter $\lambda$. Differentiation of the time-ordered propagator gives
\begin{equation}
 \left.\partial_\lambda U_\lambda(T)\right|_0
 =-\ii U_c(T)\int_0^T U_c^\dagger(t)V_DU_c(t)\,dt .
\end{equation}
Taking the expectation in a clean eigenstate and differentiating its eigenvalue yields
\begin{equation}
 \left.\partial_\lambda\varepsilon_\alpha\right|_0
 =\sum_l V_l\int_0^1 p_{l,\alpha}(x)\,dx ,
 \label{eq:hf}
\end{equation}
where $p_{l,\alpha}(x)=|\bra{l}U_c(xT)\ket{\alpha_c}|^2$.
We work with an isolated left mode in each gap. For a finite chain this treatment neglects the exponentially small hybridization with the opposite end. If this hybridization is resolved, one must first
diagonalize the effective Hamiltonian in the
nearly degenerate edge subspace.

For $0<x<1/4$ the intracell rotation angle is $\pi x$. The difference $p_{l,\pi}-p_{l,0}$ equals $-w_j\cos(2\pi x)$ on $A_j$ and $+w_j\cos(2\pi x)$ on $B_j$. At $x=1/4$ the two states restricted to $(B_j,A_{j+1})$ satisfy
\begin{equation}
 \frac{1}{\sqrt2}\binom{v_j}{-\ii v_{j+1}}
 =\frac{\ii(-1)^{j-1}}{\sqrt2}
 \binom{-\ii u_j}{u_{j+1}} .
\end{equation}
The vectors differ only by a phase. Evolution on this bond therefore preserves equality of the two site occupations throughout the intercell step. The isolated end sites also have equal occupations in the two states. In the last quarter the density differences repeat those of the first quarter in reverse order. The net coefficient is $2\int_0^{1/4}\cos(2\pi x)dx=1/\pi$, giving Eq.~\eqref{eq:delta_first}.

Real hopping amplitudes imply $\Gamma H_\lambda(t)\Gamma=-H_{-\lambda}(t)$. Complex conjugation of the Schr\"odinger equation then gives $U_{-\lambda}(T)=\Gamma U_\lambda^*(T)\Gamma$. On continuously tracked nondegenerate branches, $\theta_0$ and $\theta_\pi-\pi$ are odd functions of $\lambda$ near zero. The next possible correction to $\Delta^{(1)}$ is of order $V^3T^2$.

\section{Resonance line shape and finite-time resolution}
\label{app:resolution}
\begin{figure}[htbp]
\centering
\includegraphics[width=\linewidth]{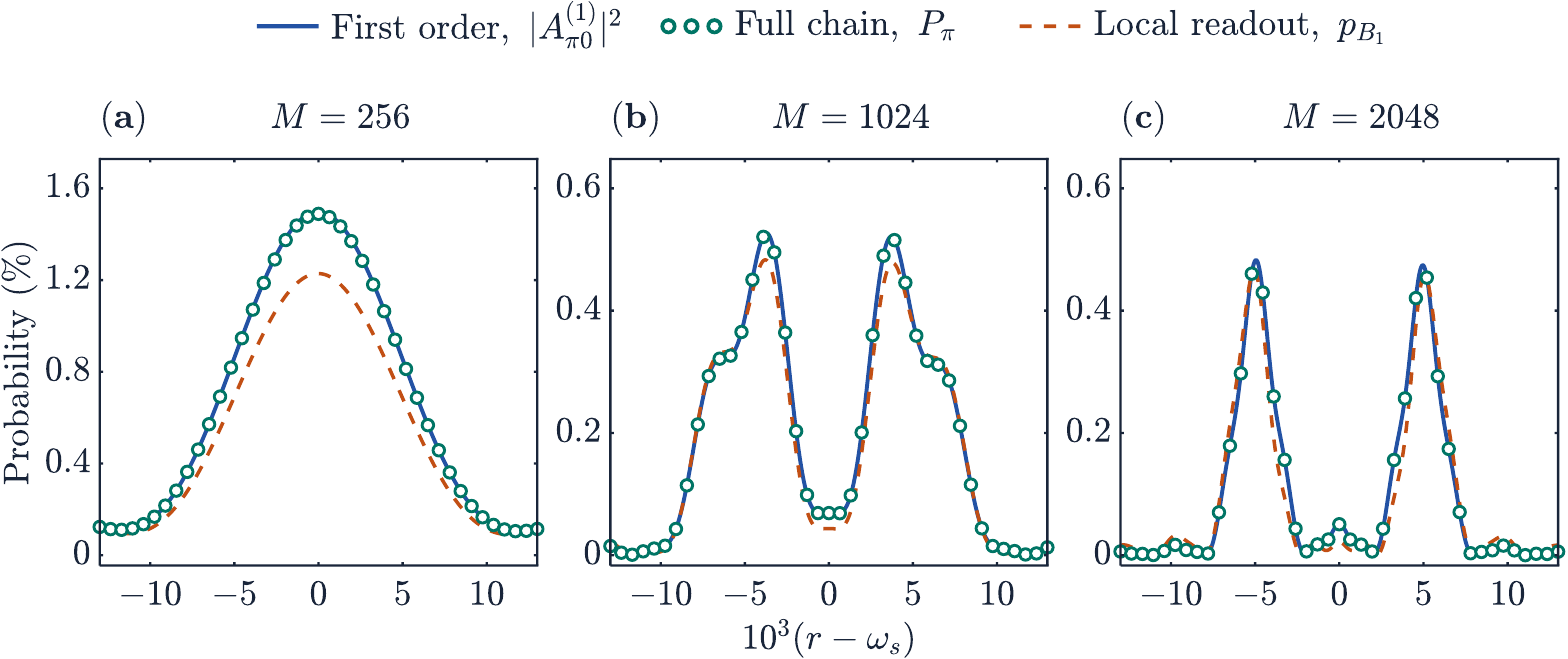}
\caption{
Evolution of the resonance profile with increasing
interrogation time for (a) $M=256$, (b) $M=1024$,
and (c) $M=2048$.
The same realization of independent onsite
potentials as in Fig.~\ref{fig:doublet}(b) is used, with
$|\Delta|\simeq0.0051$ at $r=\omega_s$.
The signal amplitude is adjusted to keep $bM=0.25$.
The blue solid lines show $|A_{\pi0}^{(1)}|^2$
obtained from Eq.~\eqref{eq:iv-amplitude}, the green circles show
$P_\pi$ obtained from the full lattice dynamics,
and the orange dashed lines show $p_{B_1}$
for the clean initial state $|0_c\rangle$.
All other parameters are the same as in Fig.~\ref{fig:doublet}(b).
}
    \label{fig:doublet-time}
\end{figure}
\subsection{Transition amplitude}

Let $U_D(\tau)$ denote the evolution operator of the disordered
chain in the absence of the signal, with $U_D(T)=U$. Define
\begin{equation}
g(x)=\langle\pi|U_D^\dagger(xT)X_1U_D(xT)|0\rangle,
\quad 0\le x<1.
\label{eq:iv-g}
\end{equation}
At $\tau=(m+x)T$, we have $U_D(\tau)=U_D(xT)U^m$ by periodicity.
Using $\lambda_\pi^*\lambda_0=-e^{i\eta}$, we find
\begin{equation}
\langle\pi|U_D^\dagger(\tau)X_1U_D(\tau)|0\rangle
=(-1)^m e^{im\eta}g(x).
\label{eq:iv-matrix}
\end{equation}
To first order in $b$, the transition amplitude at $\varphi=0$ is
\begin{equation}
\begin{aligned}
A_{\pi0}^{(1)}
={}&-ibT e^{-iM\theta_\pi}\sum_{m=0}^{M-1}(-1)^m e^{im\eta} \\
&\times\int_0^1 g(x)\cos[(m+x)q]\,dx,
\end{aligned}
\label{eq:iv-integral}
\end{equation}
where $q=\omega_s T=\pi+\delta$. Expanding the cosine and using
$(-1)^m e^{i\sigma m q}=e^{i\sigma m\delta}$ for $\sigma=\pm1$,
we obtain
\begin{equation}
A_{\pi0}^{(1)}=-\frac{ibT}{2}e^{-iM\theta_\pi}
\sum_{\sigma=\pm1} f_\sigma(q)S_M(z_\sigma),
\label{eq:iv-amplitude}
\end{equation}
where $z_\sigma=\eta+\sigma\delta$ and
\begin{equation}
f_\sigma(q)=\int_0^1 g(x)e^{i\sigma qx}\,dx,\quad
S_M(z)=\sum_{m=0}^{M-1}e^{imz}.
\label{eq:iv-sums}
\end{equation}

The step Hamiltonians are real and the drive is symmetric
about $T/2$, so $U_D((1-x)T)=U_D^*(xT)U$. The real and
imaginary parts of the symmetric unitary matrix $U$ commute.
We can thus choose its eigenvectors to be real, which gives
$g(1-x)=-e^{i\eta}g^*(x)$. Substituting $x\to1-x$ in
Eq.~\eqref{eq:iv-sums} yields
$f_\sigma(q)=e^{iz_\sigma}f_\sigma^*(q)$. Hence
$\widetilde f_\sigma=e^{-iz_\sigma/2}f_\sigma(q)$ is real.
Summing the geometric series gives
\begin{equation}
\frac{f_\sigma(q)S_M(z_\sigma)}{M}
=\widetilde f_\sigma e^{iMz_\sigma/2}
\frac{\operatorname{sinc}(Mz_\sigma/2)}
     {\operatorname{sinc}(z_\sigma/2)}.
\label{eq:c-period-sum}
\end{equation}

In the clean chain, $g(x)=\mathcal{N}^2 f(x)$. At $q=\pi$,
the Fourier integral in Eq.~\eqref{eq:edge-fourier} gives
$f_\pm(\pi)=\mathcal{N}^2D(\pi,d)$. For weak disorder and
$|\delta|,|\eta|\ll1$, we approximate $\widetilde f_\sigma$ by its
clean resonant value and $\operatorname{sinc}(z_\sigma/2)$ by unity.
The accumulated phases $Mz_\sigma=v+\sigma u$ need not be small.
Retaining them in Eq.~\eqref{eq:c-period-sum} gives
\begin{equation}
A_{\pi0}^{(1)}\simeq -ibt e^{-iM\theta_\pi}
\mathcal{N}^2D(\pi,d)C(u,v),
\label{eq:c-weak-amplitude}
\end{equation}
where the integral in Eq.~\eqref{eq:iv-C} can be written as
\begin{equation}
C(u,v)=\frac{1}{2}\sum_{\sigma=\pm1} e^{i(v+\sigma u)/2}
\operatorname{sinc}\!\left(\frac{v+\sigma u}{2}\right).
\label{eq:c-coherent-sum}
\end{equation}
With $s_\pm=\operatorname{sinc}[(v\pm u)/2]$, the line shape is
\begin{equation}
4L(u,v)=s_+^2+s_-^2+2s_+s_-\cos u.
\label{eq:c-interference}
\end{equation}

\subsection{Resolution of the doublet}

As $|v|$ increases, the two side peaks first reach the height
of the central peak when
\begin{equation}
\partial_u L(u_*,v)=0,\qquad L(u_*,v)=L(0,v),
\label{eq:c-equal-height}
\end{equation}
where $\pm u_*$ denote the two dominant side maxima and
$u_*>0$. Solving these equations numerically gives
$u_*\simeq3.75615$ and $|v|\simeq3.53669$.

The center remains a local maximum at this threshold.
To find when it first becomes a local minimum, we expand
Eq.~\eqref{eq:c-interference} about $u=0$. With $y=v/2$
and $s(y)=\operatorname{sinc}y$, we find
\begin{equation}
L(u,v)=s^2(y)+\frac{u^2}{4}s(y)[s''(y)-s(y)]+O(u^4).
\label{eq:c-curvature}
\end{equation}
The curvature first changes sign at the smallest positive
root of $(1-y^2)\sin y=y\cos y$, corresponding to
$|v|\simeq5.48741$. Both thresholds refer to the symmetric
line shape in Eq.~\eqref{eq:c-interference}.

In Fig.~\ref{fig:doublet-time}, the values of $|v|$ at $r=\omega_s$
are $1.30$, $5.19$, and $10.37$ in panels
(a)--(c), respectively.
The central peak dominates in (a).
In (b), $|v|$ lies between the two thresholds,
so the line shape exhibits two dominant side
peaks and a shallow central maximum.
The doublet is well resolved in (c).
In each scan, the maximum absolute difference
between $|A_{\pi0}^{(1)}|^2$ and the full-chain
transition probability $P_\pi$ is less than
$1\%$ of the peak value of $P_\pi$.

\section{Information in amplitudes and phases}\label{app:info}
\begin{figure}[htbp]
\centering
\includegraphics[width=0.7\linewidth]{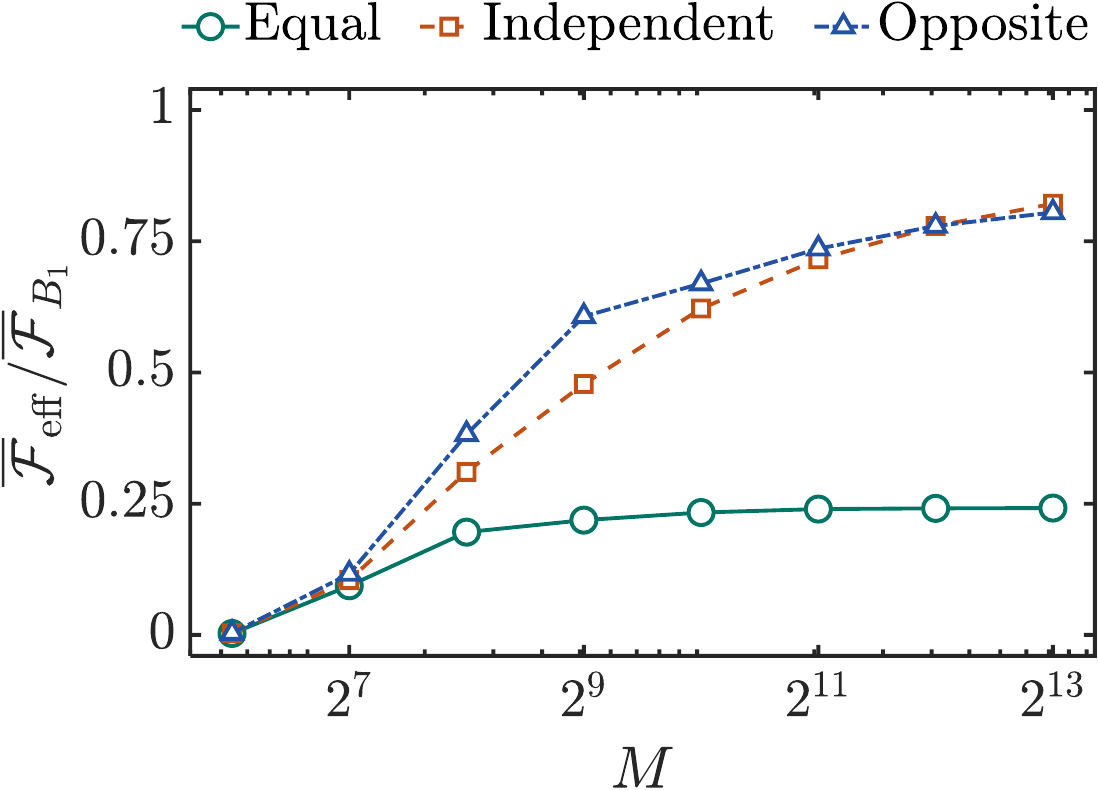}
\caption{Fraction of the end-site Fisher information
retained when the initial phase is unknown and common
to all measurements. The true initial phase is
$\varphi=0$. We use the same parameters and scan
frequencies as in Fig.~\ref{fig:fi}, with $bM=0.25$.
For each disorder realization, we calculate
$\overline{\mathcal{F}}_{\mathrm{eff}}$ from the
scan-averaged Fisher information matrix using Eq.~\eqref{eq:phase_eff}.
The curves show the arithmetic mean of
$\overline{\mathcal{F}}_{\mathrm{eff}}/
\overline{\mathcal{F}}_{B_1}$ over $10^4$ disorder
realizations for each type of onsite disorder.}
\label{fig:phase}
\end{figure}

\subsection{Integrated information in the two-mode limit}

Let $\gamma=\mathcal N^2D(\pi,d)$. In the interaction picture the weak transition amplitude is $-\ii bt\gamma C$. The leading contribution to the QFI is $4b^2t^4\gamma^2|\partial_u C|^2$. Normalization and the subtraction of the global phase affect this expression only at higher order. The leading binary information is $4b^2t^4\gamma^2\mathcal N^2(\partial_u|C|)^2$. The phase term $R^2(\partial_u\chi)^2$ in
Eq.~\eqref{eq:phase} contributes to the QFI
but is absent from the Fisher information
obtained from the end-site occupation.

For $\varphi=0$ we have $\partial_u C=-\int_0^1s\exp(\ii vs)\sin(us)\,ds$. The sine-transform form of Parseval's identity gives Eq.~\eqref{eq:parseval}. At $v=0$, $C$ is real and the integrals coincide after dividing out the detection weight. To justify the resolved limit, first integrate over windows of fixed radius $R$ about $u=\pm v$. As $|v|\to\infty$ the other amplitude and its derivative vanish uniformly in each window. Apart from isolated zeros the integrand tends to that of a single line. The bound $(\partial_u L)^2/L\leq4|\partial_uC|^2$ controls the zeros. Outside the two windows, the integral of the bound is $O(1/R)$ because the two translated sinc functions and their derivatives have square-integrable tails. Taking $R\to\infty$ gives $J(\infty)=\pi/3$.

The derivation extends to an isolated pair of Floquet
states $|i\rangle$ and $|f\rangle$ with quasienergy spacing
$\pi/T+\Delta$ modulo $2\pi/T$. For a general probe
operator $X$, the resonant matrix elements are
\begin{equation}
 h_\pm=\int_0^1
 \langle f|U_0^\dagger(xT)XU_0(xT)|i\rangle
 e^{\pm i\pi x}\,dx,
\end{equation}
where $U_0$ denotes the signal-free evolution at
$\Delta=0$. For $|h_+|=|h_-|=h>0$, we write
$h_\pm=he^{i(\alpha\pm\vartheta)}$.
Following Appendix~C, the first-order transition amplitude
at $\varphi=0$ is, up to an overall phase,
\begin{equation}
\begin{aligned}
 A_{fi}^{(1)}&\simeq-ibth C_\vartheta(u,v),\\
 C_\vartheta(u,v)&=\int_0^1 e^{ivs}
 \cos(us+\vartheta)\,ds .
\end{aligned}
\end{equation}
For a population measurement with
$p\simeq\zeta|A_{fi}^{(1)}|^2$, where $\zeta$ is a
constant detection weight, the same weak-excitation
and scan approximations give
\begin{equation}
\begin{aligned}
 \overline{\mathcal F}_{\rm occ}(v)
 &\simeq\frac{\zeta b^2t^3h^2}{W}J_\vartheta(v),\\
 J_\vartheta(v)
 &=4\int_{-\infty}^{\infty}
 (\partial_u|C_\vartheta|)^2\,du .
\end{aligned}
\end{equation}
At $v=0$, $C_\vartheta$ is real. The sine and cosine
transforms in $\partial_u C_\vartheta$ have opposite
parity, so their cross term integrates to zero.
Parseval's identity then gives
$J_\vartheta(0)=4\pi/3$, independently of $\vartheta$.
In the resolved limit, each resonance contributes
$\pi/6$, giving $J_\vartheta(\infty)=\pi/3$.
The model-dependent factors $h$ and $\zeta$ cancel
in the ratio at fixed coupling and detection weight,
yielding the same fourfold enhancement.

\subsection{Effect of the initial phase of the ac signal}
\label{app:initial_phase}

For an arbitrary initial phase $\varphi$ of the ac signal,
each term in the sum in Eq.~\eqref{eq:iv-amplitude}
acquires a factor $e^{i\sigma\varphi}$.
Equation~\eqref{eq:iv-C} then generalizes to
\begin{equation}
C_\varphi(u,v)
=\int_0^1 e^{ivs}\cos(us+\varphi)\,ds.
\end{equation}
Defining
$s_\pm=\operatorname{sinc}[(v\pm u)/2]$,
we obtain
\begin{equation}
|C_\varphi(u,v)|^2
=\frac{1}{4}\bigl[
s_+^2+s_-^2
+2s_+s_-\cos(u+2\varphi)\bigr].
\end{equation}
Under $u\to-u$, the two factors $s_+$ and $s_-$
interchange. The line shape is therefore generally
asymmetric about $u=0$ when
$\sin(2\varphi)\neq0$. At the midpoint,
\begin{equation}
|C_\varphi(0,v)|^2
=\cos^2\varphi\,\operatorname{sinc}^2(v/2).
\end{equation}
Even when the two resonance conditions coincide
($v=0$), an initial phase $\varphi=\pi/2$
suppresses the response at the midpoint.

The initial phase also affects the attainable
frequency precision. If the same unknown phase
$\varphi$ is shared by all measurements, a small
change in $\varphi$ can mimic a frequency shift.
For a calibrated device, we treat $\omega_s$ and
$\varphi$ as two unknown parameters. The classical
Fisher information matrix averaged over the
$K$ scan settings is
\begin{equation}
\overline{\mathcal F}_{ij}
=\frac{1}{K}\sum_{k=1}^{K}
\frac{(\partial_i p_k)(\partial_j p_k)}
{p_k(1-p_k)},
\label{eq:phase_matrix}
\end{equation}
where $p_k=p_{B_1,k}$,
$i,j\in\{\omega,\varphi\}$, and $\omega$ indexes
$\omega_s$. Eliminating the unknown phase as a
nuisance parameter gives the effective Fisher
information for frequency estimation~\cite{Liu2020,SuzukiQubit2020,Suzuki2020,Suzuki2024},
\begin{equation}
\overline{\mathcal F}_{\mathrm{eff}}
=\overline{\mathcal F}_{\omega\omega}
-\frac{\overline{\mathcal F}_{\omega\varphi}^{\,2}}
{\overline{\mathcal F}_{\varphi\varphi}}.
\label{eq:phase_eff}
\end{equation}
Since the initial phase is common to all scan
settings, the Fisher information matrix is
averaged over the settings before eliminating
$\varphi$. In the following, we evaluate the
matrix at the true initial phase $\varphi=0$,
with both derivatives taken before setting
$\varphi=0$.

At $v=\varphi=0$, the sine transforms for
$\partial_u C_\varphi$ and
$\partial_\varphi C_\varphi$ carry weights
$s$ and $1$, respectively. With $t$ held fixed
across the narrow scan, Parseval's identity
gives the dimensionless integrated Fisher
information matrix for $(t\omega_s,\varphi)$
in the weak-excitation limit,
\begin{equation}
4\pi\int_0^1
\begin{pmatrix}
s^2&s\\
s&1
\end{pmatrix}ds
=4\pi
\begin{pmatrix}
1/3&1/2\\
1/2&1
\end{pmatrix}.
\end{equation}
Eliminating the common phase leaves
$4\pi(1/3-1/4)=\pi/3$, which is one quarter
of the integrated frequency information
$4\pi/3$ obtained for a known initial phase.

Figure~\ref{fig:phase} shows the fraction of the end-site
Fisher information retained when the initial
phase is unknown.
At $M=2^{13}=8192$, the disorder-averaged fraction is
approximately $0.242$ for equal potentials, in close
agreement with the theoretical prediction of $1/4$.
For independent and opposite potentials, the
corresponding fractions are approximately $0.821$
and $0.805$, respectively.
Thus, an unknown initial phase has a much
stronger effect when the two resonances coincide.
Much of the enhancement associated with
coincident resonances therefore relies on
knowledge of the initial phase.
A phase randomized independently in each
measurement would require a different
statistical treatment.

\renewcommand{\bibfont}{\small\linespread{0.955}\selectfont}
\bibliographystyle{unsrtnat}
\bibliography{references}
\end{document}